\documentclass[a4paper,fleqn]{cas-dc}

\usepackage[numbers]{natbib}
\usepackage[switch]{lineno}

\def\tsc#1{\csdef{#1}{\textsc{\lowercase{#1}}\xspace}}
\tsc{WGM}
\tsc{QE}

\begin{document}
\let\WriteBookmarks\relax
\def\floatpagepagefraction{1}
\def\textpagefraction{.001}

\shorttitle{High-speed fine-pixel CMOS camera system}    

\shortauthors{K. Hagino et~al.}  

\title [mode = title]{Development of a high-speed fine-pixel CMOS camera system for solar-flare X-ray polarimetry}  



%

\author[1,2,3]{Kouichi Hagino}[orcid=0000-0003-4235-5304]
\cormark[1]
\ead{kouichi.hagino.aa@riken.jp}
\cortext[1]{Corresponding author}

\author[1]{Tatsuaki Kato}
\author[1,2]{Toshiya Iwata}
\author[1]{Masahiro Ichihashi}
\author[1]{Hiroumi Matsuhashi}
\author[1]{Gen Fujimoto}
\author[1]{Riki Sato}
\author[4]{Hirokazu Odaka}
\author[5]{Noriyuki Narukage}
\author[1]{Shota Arai}
\author[1]{Takahiro Minami}
\author[3,1]{Satoshi Takashima}
\author[1]{Aya Bamba}
\affiliation[1]{organization={Department of Physics, the University of Tokyo},
                addressline={7-3-1 Hongo}, 
                city={Bunkyo-ku},
                postcode={113-0033}, 
                state={Tokyo},
                country={Japan}}
\affiliation[2]{organization={RIKEN Pioneering Research Institute},
                addressline={2-1 Hirosawa}, 
                city={Wako},
                postcode={351-0198}, 
                state={Saitama},
                country={Japan}}
\affiliation[3]{organization={RIKEN Nishina Center},
                addressline={2-1 Hirosawa}, 
                city={Wako},
                postcode={351-0198}, 
                state={Saitama},
                country={Japan}}
\affiliation[4]{organization={Department of Physics, Osaka University},
                addressline={1-1 Machikaneyama-cho}, 
                city={Toyonaka},
                postcode={560-0043}, 
                state={Osaka},
                country={Japan}}
\affiliation[5]{organization={National Astronomical Observatory of Japan},
                addressline={2-21-1 Osawa}, 
                city={Mitaka},
                postcode={181-8588}, 
                state={Tokyo},
                country={Japan}}                






\begin{abstract}
We have developed a high-speed, fine-pixel CMOS camera system for solar-flare X-ray polarimetry.
The system consists of a CMOS image sensor with a pixel pitch of 2.5~$\mu$m and an imaging area of $12.8\times12.8$~mm$^2$, together with a readout system based on a Zynq system-on-chip (SoC).
By implementing a simple data-reduction algorithm in the programmable logic of the Zynq SoC, we achieved a readout speed of 70 frames s$^{-1}$, with a frame-loss fraction of less than 1\% at X-ray data rates of up to 40,000 pixels per frame.
The small pixel size enables measurement of the initial photoelectron emission direction within the sensor, allowing X-ray polarization to be measured with a modulation factor of 5--15\% over the energy range of 6--22~keV.
The sensitive-layer thickness is estimated to be approximately 5~$\mu$m, while the insensitive layers are estimated to consist of 0.8~$\mu$m of Si, 2.1~$\mu$m of SiO$_2$, and 0.24~$\mu$m of Cu.
These layer thicknesses yield an estimated quantum efficiency of 3--4\% at 10~keV.
Sensitivity estimates indicate that, when combined with an X-ray telescope with an effective area of approximately 10~cm$^2$, the system could detect polarization at the few-percent level in M-class solar flares under the assumed observing conditions.
\end{abstract}




\begin{keywords}
CMOS image sensor
 \sep
X-ray polarimetry
\sep
solar flare
\sep
Zynq SoC
\end{keywords}

\maketitle

\section{Introduction} \label{sec:intro}
X-ray polarization is emerging as a powerful diagnostic tool in X-ray astrophysics. The Imaging X-ray Polarimetry Explorer (IXPE), the first dedicated X-ray imaging polarimetry satellite launched in 2021, has produced a number of groundbreaking results~\cite{Weisskopf2022}. X-ray polarization probes magnetic-field configurations and geometrical structures in astrophysical sources, as demonstrated by spatially resolved measurements of magnetic fields in supernova remnants and time-variable polarization angles in relativistic jets from supermassive black holes~\cite{Vink2022,DiGesu2023}. Thus, X-ray polarimetry is an essential technique for understanding high-energy astrophysical phenomena.

Solar flares are the most energetic events in the solar system, characterized by explosive magnetic energy release that accelerates and heats plasma particles. The resulting non-thermal electrons emit intense X-rays, making solar flares the brightest X-ray sources in the sky. Unlike most astrophysical X-ray targets, solar flares uniquely allow both spatially and temporally resolved observations, with typical spatial scales of $\gtrsim 100''$ and durations of $\sim 1000$~s. X-ray polarimetry of solar flares provides a direct probe of non-thermal electrons, enabling discrimination between thermal and non-thermal emission and offering insights into energy partition and particle transport~\cite{Jeffrey2020}.

Despite their importance, solar flare X-ray polarization has not been conclusively detected, mainly because the polarized emission is expected above 10~keV, where non-thermal emission dominates~\cite[e.g.,][]{Suarez-Garcia2006}. Although IXPE is highly sensitive, its gas-based focal plane detector is not suitable for hard X-rays above 10~keV. To overcome this limitation, we adopt a solid-state Si detector with higher density as a solar flare X-ray polarimeter. The polarization measurement relies on the photoelectric effect, in which the emission direction of photoelectrons reflects the incident X-ray polarization. However, electron tracks in Si are only a few micrometers long, requiring extremely fine spatial resolution. Moreover, solar flares produce extremely high X-ray fluxes, which require high-speed readout to efficiently record a large number of events without significant pile-up.

In this study, we developed a solar-flare X-ray polarimeter based on fine-pixel CMOS sensors with pixel sizes of a few micrometers and high-speed readout capability to meet these requirements.
Section~\ref{sec:system} describes the camera system and data-reduction algorithm developed for high-speed readout.
Section~\ref{sec:exp} presents the experimental evaluation of the modulation factor and quantum efficiency, and Section~\ref{sec:feasibility} assesses the feasibility of future solar-flare X-ray polarimetry by estimating the polarization sensitivity.
A preliminary report on this development was presented in the Proceedings of SPIE~\cite{Hagino2025}.
This paper provides a more detailed description of the camera system and readout architecture, together with the results of the detector characterization and polarization-sensitivity evaluation.

\section{High-speed fine-pixel CMOS camera system}\label{sec:system}
\subsection{Camera system design}
\begin{table}
\caption{Specifications of the fine-pixel CMOS sensor GMAX0505 and the readout board SPMU-002}
\centering
\begin{tabular}{ll}
\hline\hline
GMAX0505 &\\
\hline
Type & Front-illuminated 				\\
Pixel size & 2.5 $\mu$m $\times$ 2.5 $\mu$m\\
Number of pixels & 25M (5120 $\times$ 5120)\\
Imaging area & 12.8 mm $\times$ 12.8 mm\\
Maximum frame rate & 150 fps (10 bit), 42 fps (12 bit)\\
\hline\hline
SPMU-002 &\\
\hline
SoC & Xilinx Zynq UltraScale+ MPSoC\\
CPU & Quad Core ARM Coretex-A53\\
Memory & DDR4 4GB\\
\hline\hline
\end{tabular}
\label{tab:spec}
\end{table}

We developed an X-ray polarimeter system using the 2.5-$\mu$m-pixel CMOS sensor GMAX0505.
The polarimeter system consists of two main components: the GMAX0505 CMOS sensor developed by Gpixel and a Zynq-based readout board, SPMU-002, developed by the University of Tokyo and Shimafuji Electric Inc.
The basic specifications are summarized in { Table}~\ref{tab:spec}.
The GMAX0505 is a front-illuminated CMOS sensor with 25 Mpixels and an imaging area of $12.8\times12.8~\mathrm{mm^2}$.
It can be operated at a high frame rate with a maximum frame rate of 150 frames per second (fps) for a 10-bit Analog-to-Digital Converter (ADC) and 42 fps for a 12-bit ADC.
Its 2.5-$\mu$m pixel size enables measurement of the photoelectron track and hence determination of the photoelectron emission direction.
The SPMU-002 is a Zynq UltraScale+-based system-on-chip (SoC) board for controlling cameras and sensors.
It integrates a quad-core ARM Cortex-A53 processor, 4~GB DDR4 memory, and programmable logic (PL), with interfaces including Gigabit Ethernet and 4 lanes of PCIe.
The PL can be configured with dedicated control and data-processing logic for various sensors, enabling flexible and high-speed sensor readout.

The concept of a fine-pixel CMOS X-ray polarimeter based on GMAX0505 was previously established and experimentally demonstrated~\cite{Odaka2020,Odaka2027,Iwata2024,Tamba2024}.
In this study, both the sensor and readout boards were improved to achieve high-speed readout.
The GMAX0505 CMOS sensor is mounted on a compact sensor board with a diameter of less than 80~mm.
The sensor board is powered by $\pm5$~V supplied from SPMU-002.
The sensor control and data acquisition procedures are essentially the same as those used in the previous system with an older Zynq-based readout board, ZDAQ~\cite{Ishikawa2018}.
The sensor is controlled by the PL of SPMU-002.
Sensor data are transferred to the PL via Low-Voltage Differential Signaling (LVDS) and temporarily stored in 4~GB DDR4 memory.
The processing system (PS) on SPMU-002 then stores the data on connected storage or transfers it to external computers.
The main improvements over the previous system are the increased LVDS data rate and parallelization of the data transfer.
The per-channel data rate was increased from 300~Mbps in ZDAQ to 900~Mbps in SPMU-002, while data transfer was parallelized over 24 channels, enabling data transfer to DDR4 memory at 70~fps.

\subsection{Onboard data reduction}
For high-flux solar flare observations, high-speed data transfer to DDR4 memory alone is not sufficient.
The X-ray event data must also be efficiently stored or transmitted.
Without data reduction, it is difficult to store the sensor data at a high readout speed of 70~fps, because each frame contains approximately 50~MB of data, corresponding to a required data-writing rate of $\sim30$~Gbps.
In the current system, the storage process is limited to approximately 1~fps, which is much slower than the data transfer rate from the sensor to DDR4 memory.
Furthermore, for future satellite-based missions, onboard data reduction is essential because of the limited data transfer rate between satellites and ground stations.
Therefore, data reduction in SPMU-002 is required to store and transmit the X-ray event data efficiently.

\begin{figure}
\centering
\includegraphics[width=\hsize]{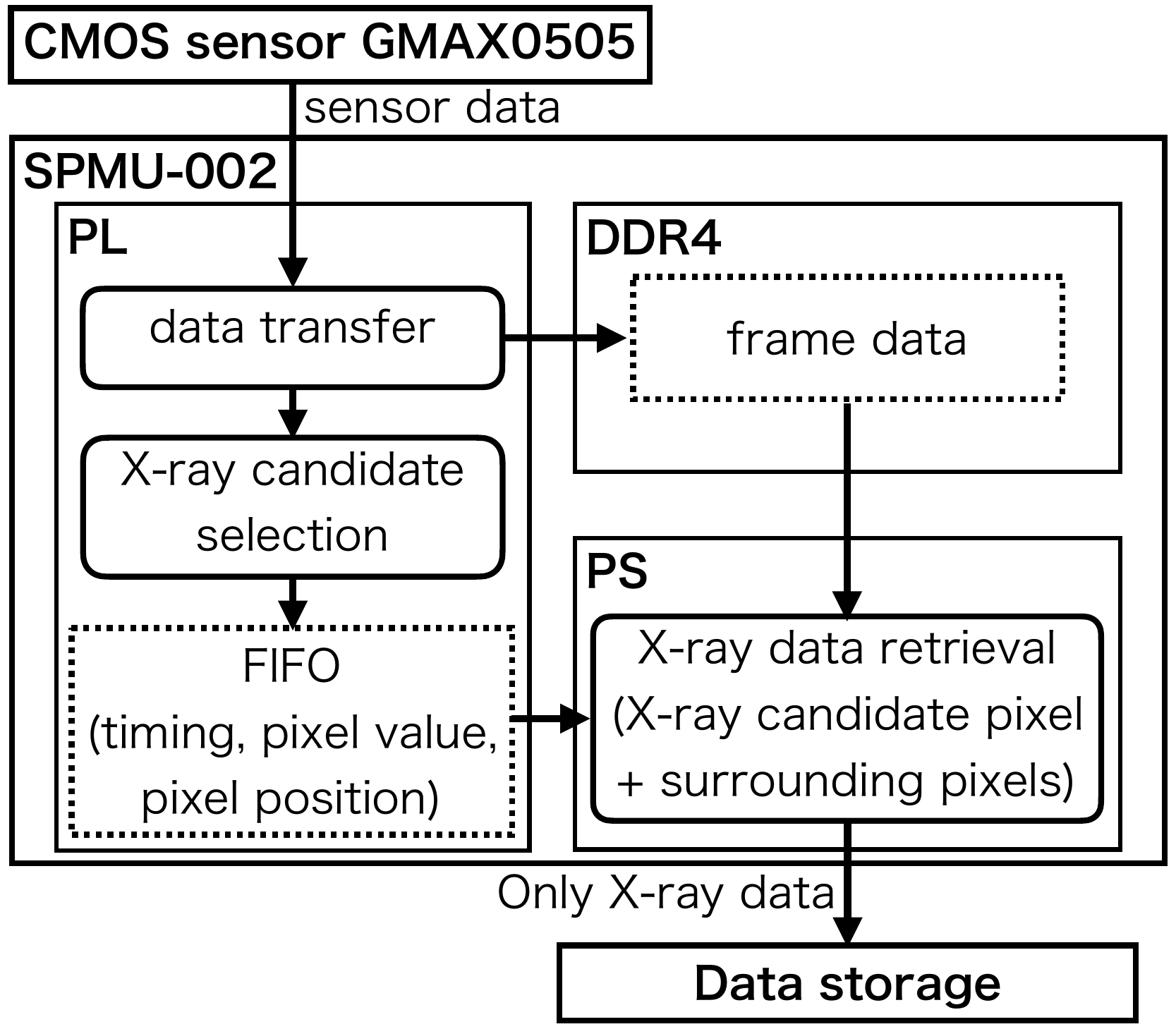}
\caption{Schematic diagram of data reduction and X-ray event data retrieval in the PL and PS of SPMU-002.}
\label{fig:reduction}
\end{figure}

For efficient data storage, we implemented onboard data reduction in the {programmable logic (PL)} and X-ray event data retrieval in the {processing system (PS)} of SPMU-002, as shown in Fig.~\ref{fig:reduction}.
In the PL, the X-ray candidate selection process was implemented.
In this process, the data transferred from the CMOS sensor is compared with a predefined threshold.
If the pixel value exceeds the threshold, the timing, pixel value, and pixel position are recorded in a FIFO implemented in the PL.
The PS uses the X-ray candidate information stored in the FIFO to retrieve the corresponding pixel data from DDR4 memory.
For each candidate pixel, the surrounding pixel data are also retrieved to preserve the spatial information needed for photoelectron track reconstruction and polarization analysis.
The retrieved event data are then stored or transmitted, reducing the data volume compared with transferring the full sensor images.

{In this system, the maximum event rate that can be processed and stored is determined by the processing throughput of the PS. The PS processes the event data frame by frame, while the PL continuously acquires and transfers sensor images to DDR4 memory. If the FIFO processing for a given frame is not completed before the DDR4 write pointer advances sufficiently into the subsequent frame, the remaining FIFO data for the current frame are discarded, and the PS proceeds to the next frame. Thus, the entire frame is dropped when its event data cannot be processed in time. This prevents the processing delay from increasing over successive frames. Importantly, the sensor acquisition is not interrupted, and the exposure timing of subsequent frames remains unchanged. Since the PL records timing information with a 1-ms resolution for each frame, the photon flux can be correctly estimated even when some frames are dropped during processing.}

\begin{figure}
\centering
\includegraphics[width=\hsize]{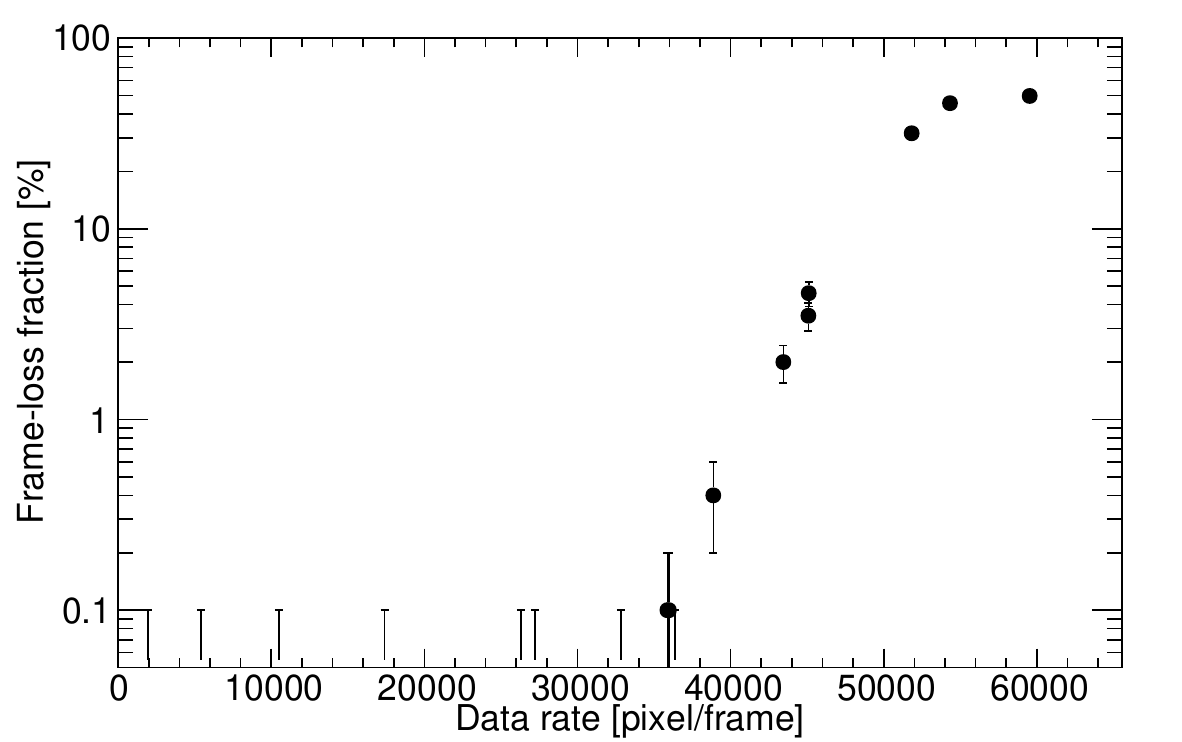}
\caption{Frame-loss fraction as a function of X-ray data rate.
}
\label{fig:loss}
\end{figure}

Fig.~\ref{fig:loss} shows the fraction of frames dropped due to insufficient processing throughput when the CMOS sensor was operated at 70~fps.
We evaluated the frame-loss fraction as a function of the data rate from DDR4 memory by varying the threshold and the size of the pixel region read out around each X-ray candidate pixel.
The results demonstrate that onboard data reduction enables operation at 70~fps with a frame-loss fraction of less than 1\% for data rates of up to 40,000 pixels per frame.
When a $5\times5$ pixel region is read out for each candidate, this limit corresponds to approximately 1,600 events per frame, or more than $10^5$ events per second.
This throughput is sufficient for solar-flare observations, as the expected count rate for an X-class flare is approximately 700 counts per frame above 10~keV, as discussed in Sec.~\ref{sec:feasibility}.

\section{Experiments for the polarization sensitivity evaluation}\label{sec:exp}
The polarization sensitivity can be quantified by the minimum detectable polarization at the 99\% confidence level, ${\rm MDP}_{99}$, ginven as
\begin{equation}
{\rm MDP}_{99}=\frac{4.29}{M\sqrt{\epsilon F_{\rm x}A_{\rm eff}T_{\rm exp}}},\label{eq:mdp}
\end{equation}
where $F_{\rm x}$, $A_{\rm eff}$, and $T_{\rm exp}$ are the X-ray source flux, effective area, and exposure time, respectively~\cite{Kislat2015}.
The modulation factor (MF), $M$, and quantum efficiency (QE), $\epsilon$, characterize the detector response and are key parameters in determining the polarization sensitivity.
Here, the MF $M$ is defined as the modulation amplitude for a 100\% polarized input, and QE $\epsilon$ is the ratio of the number of detected events to those of incident X-rays.
In this section, we experimentally evaluated these parameters: $M$ and $\epsilon$.

\subsection{Modulation factor}
\begin{figure}
\centering
\includegraphics[width=\hsize]{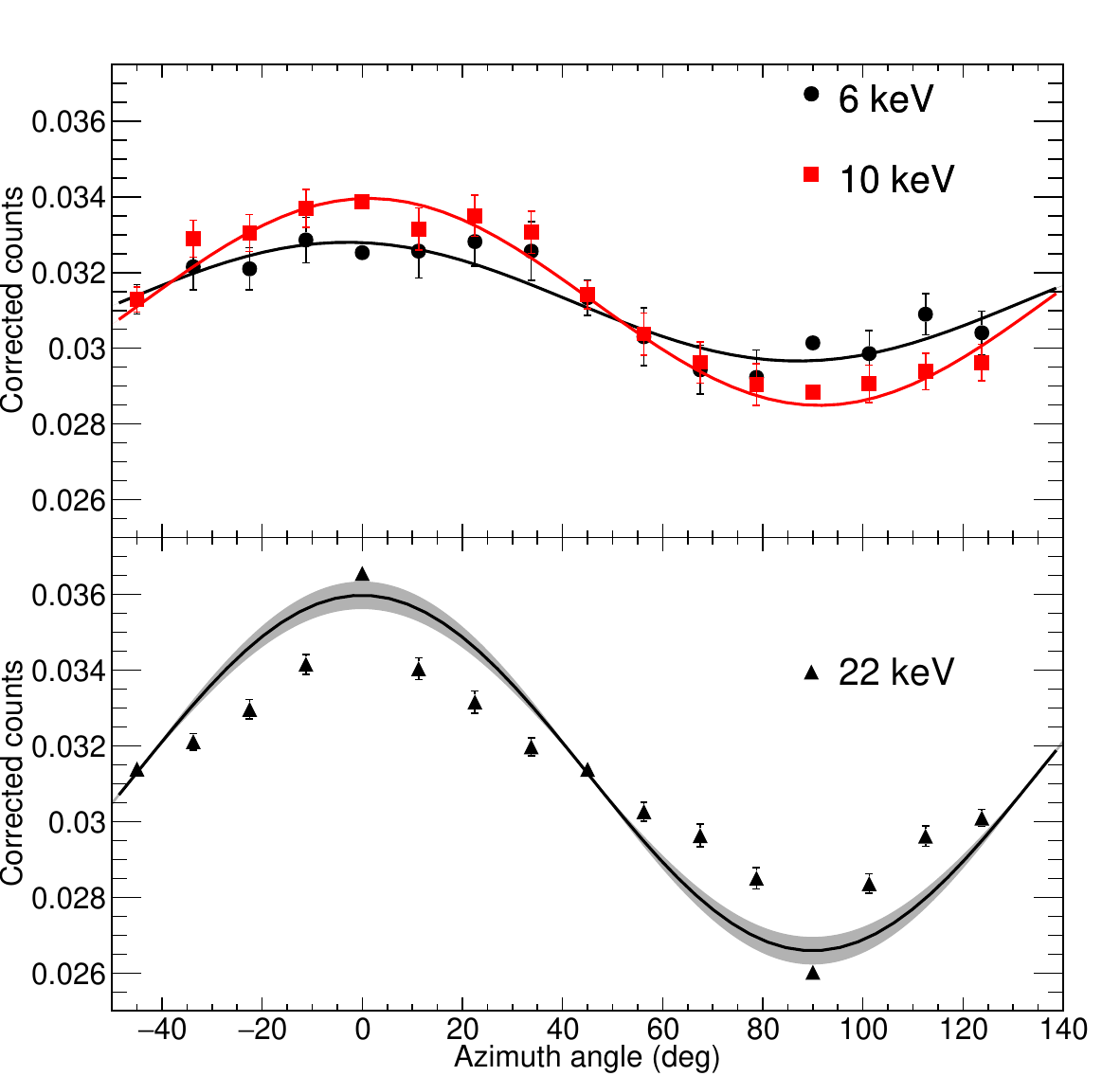}
\caption{ Modulation curves of GMAX0505 at 6 and 10 keV (top) and 22 keV (bottom).
}
\label{fig:mc}
\end{figure}
\begin{figure}
\centering
\includegraphics[width=\hsize]{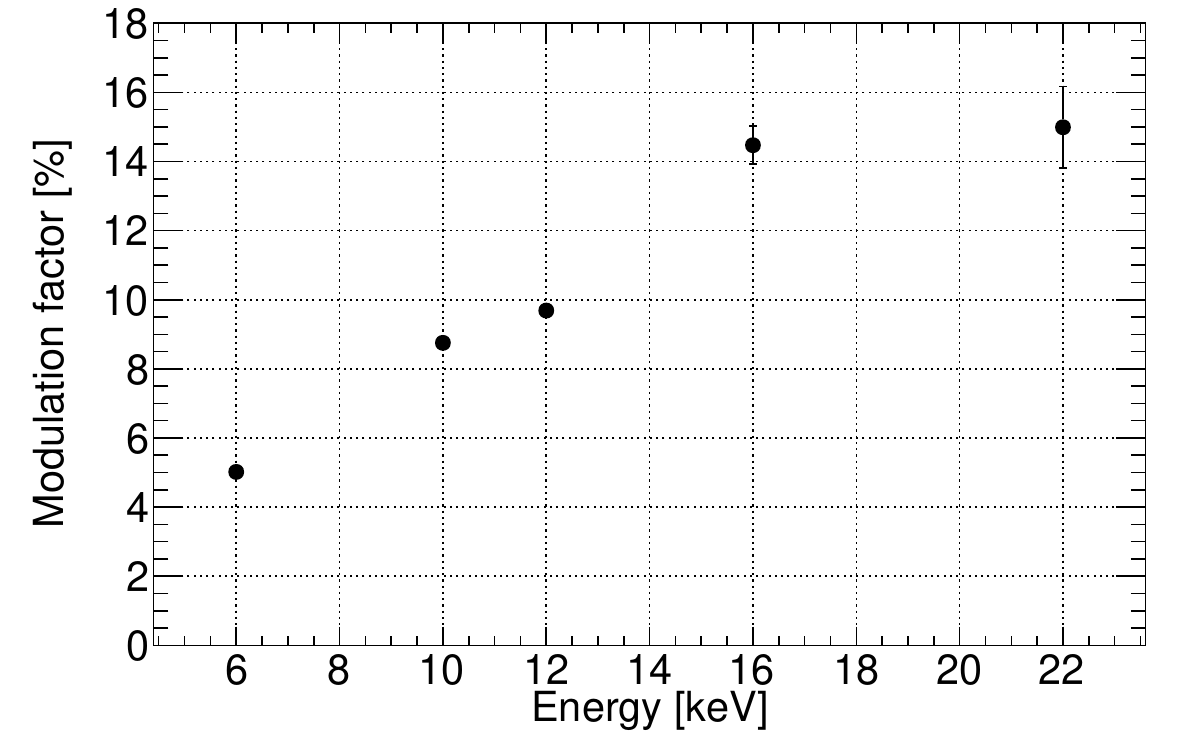}
\caption{MF of GMAX0505 as a function of incident X-ray energy.
}
\label{fig:mf}
\end{figure}

We evaluated the MF at the medium-length beamline BL20B2 of a synchrotron radiation facility, SPring-8, in Japan~\cite{Goto2001}.
In this beamline, the incident X-rays are monochromatic and linearly polarized with a polarization degree of almost 100\% ($99.31 \pm 0.03\%$ at 12.4~keV)~\cite{Asakura2019}.
We irradiated the GMAX0505 sensor with horizontally polarized X-rays and measured the photoelectron emission directions.
The measurements were also performed for different rotation angles of $45^\circ$ and $90^\circ$ to correct the geometrically anisotropic response of the sensor.

{
Figures~\ref{fig:mc} and \ref{fig:mf} show the modulation curves measured at 10 and 22~keV and the MF as a function of X-ray energy from 6 to 22~keV, respectively.}
The methods used to determine the photoelectron direction and derive the MF are the same as those described by Iwata~et~al.~\cite{Iwata2024}.
{ The modulation curves at lower energies agree well with a cosine function, whereas those at 16 and 22~keV show some deviations. These deviations may reflect the residual influence of the geometrically anisotropic response associated with the square pixel geometry, even after correction using measurements at different sensor rotation angles.
}
Over the measured energy range of 6--22~keV, the MF increases from { $5.0\pm0.1\%$ at 6~keV to $15.0\pm1.2\%$ at around 22~keV}.
{ The obtained MF values are comparable to those reported for other sensors in experimental and simulation studies~\cite{Odaka2027,Iwata2024}.}

\subsection{Quantum efficiency}
\begin{figure*}
\centering
\includegraphics[width=0.49\hsize]{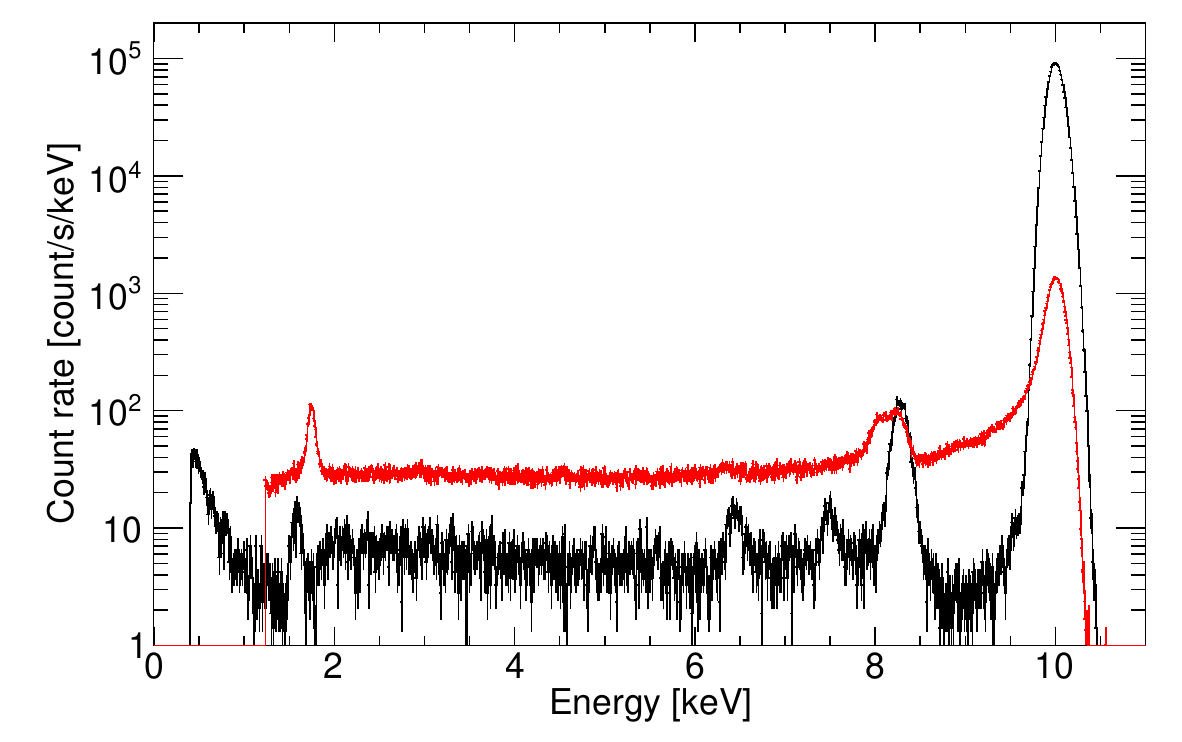}
\includegraphics[width=0.49\hsize]{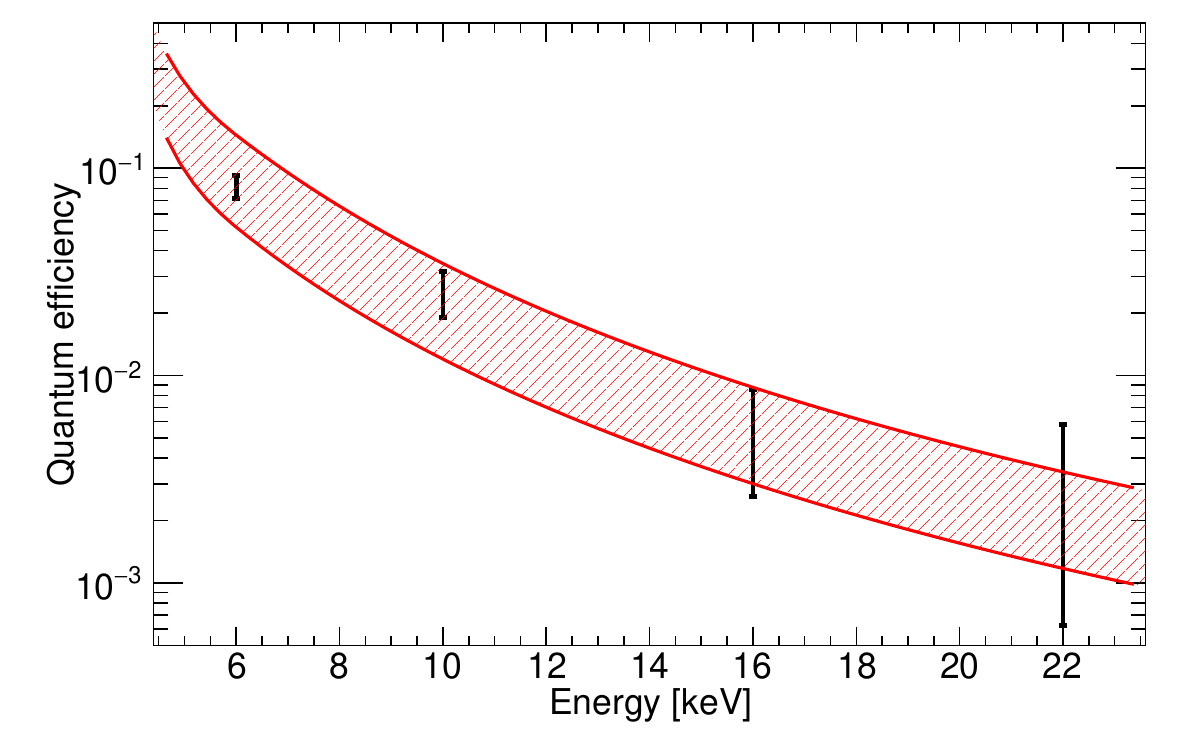}
\caption{({\it Left}) X-ray spectra at 10~keV obtained with GMAX0505 (red) and the reference SDD (black) at SPring-8.
({\it Right}) QE of GMAX0505. The red region is the best-fit QE model, considering the systematic errors.
}
\label{fig:qe_sp8}
\end{figure*}

The QE, $\epsilon$, depends on the X-ray energy and the thicknesses and compositions of the sensitive and insensitive layers.
We evaluated these thicknesses with two different methods at two different beamlines.
Utilizing BL20B2 in SPring-8, the same beamline as the MF measurement, we measured the thickness of the sensitive layer of GMAX0505 by comparing it with the well-calibrated reference sensor.
As the reference sensor, we used a silicon drift detector, Amptek XR-100 FAST SDD, composed of 500~$\mu$m-thick silicon with a 3.5 $\mu$m-thick B$_4$C entrance window.
In the experiment, incident X-ray flux was measured with this SDD, and the same X-ray beam was measured by replacing the SDD with GMAX0505.
The X-ray beam was collimated with a 4-mm$\phi$ pinhole made of 5~mm-thick aluminum, which is smaller than the collimator of the SDD, to avoid the uncertainty of the SDD's collimator size.

The QE was evaluated by dividing the detected count rate of GMAX0505 by that of SDD.
The major uncertainty of the measured QE in this experiment is due to the complex spectral response of GMAX0505, as shown in the left panel of Fig.~\ref{fig:qe_sp8}.
In the X-ray spectrum of GMAX0505, it is difficult to clearly evaluate how much of the low-energy structures corresponds to the signal from the incident 10~keV X-rays without detailed X-ray response studies.
Thus, we evaluated the maximum and minimum of the detected count rate by changing the energy integration range.
This corresponds to the large error bars in the right panel of Fig.~\ref{fig:qe_sp8}.
We fitted these upper and lower bounds with
\begin{equation}
f(E)=1-\exp(-\mu_{\rm Si}d_{\rm sens}),
\end{equation}
where $d_{\rm sens}$ is the thickness of the sensitive layer and $\mu_{\rm Si}$ is the X-ray absorption coefficient for Si depending on the incident X-ray energy.
The measured QE was fitted with the model shown by the red region in Fig.~\ref{fig:qe_sp8}, yielding an estimated sensitive-layer thickness of 1.2--5.7~$\mu$m.

\begin{figure*}
\centering
\includegraphics[width=0.45\hsize]{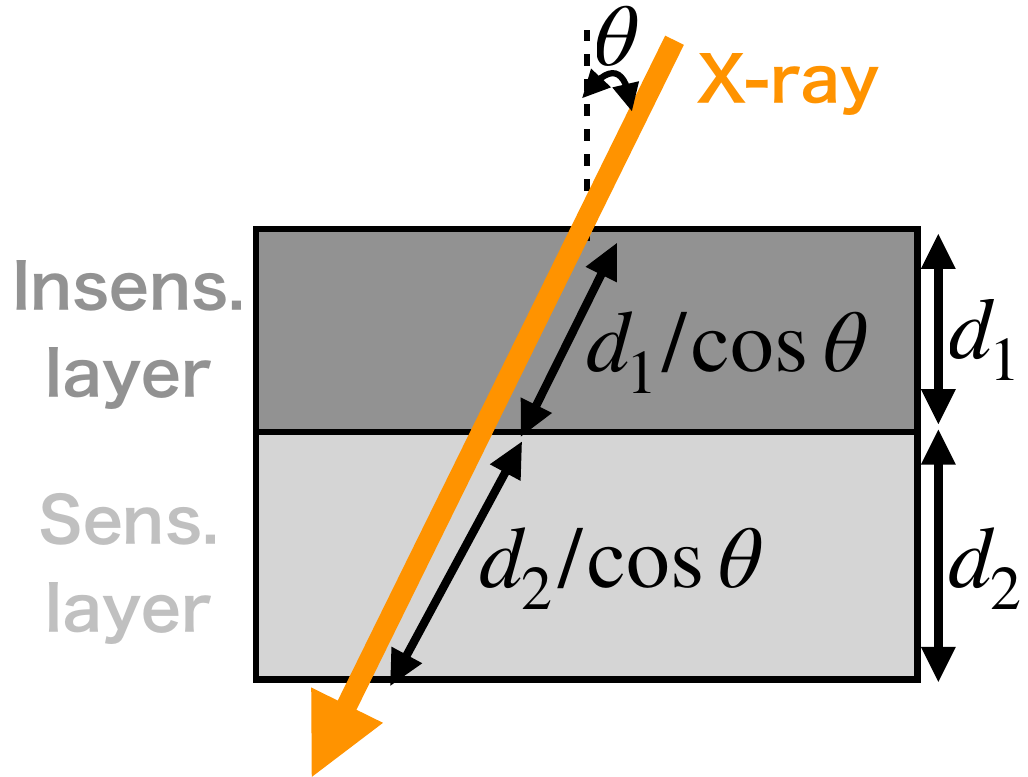}
\includegraphics[width=0.54\hsize]{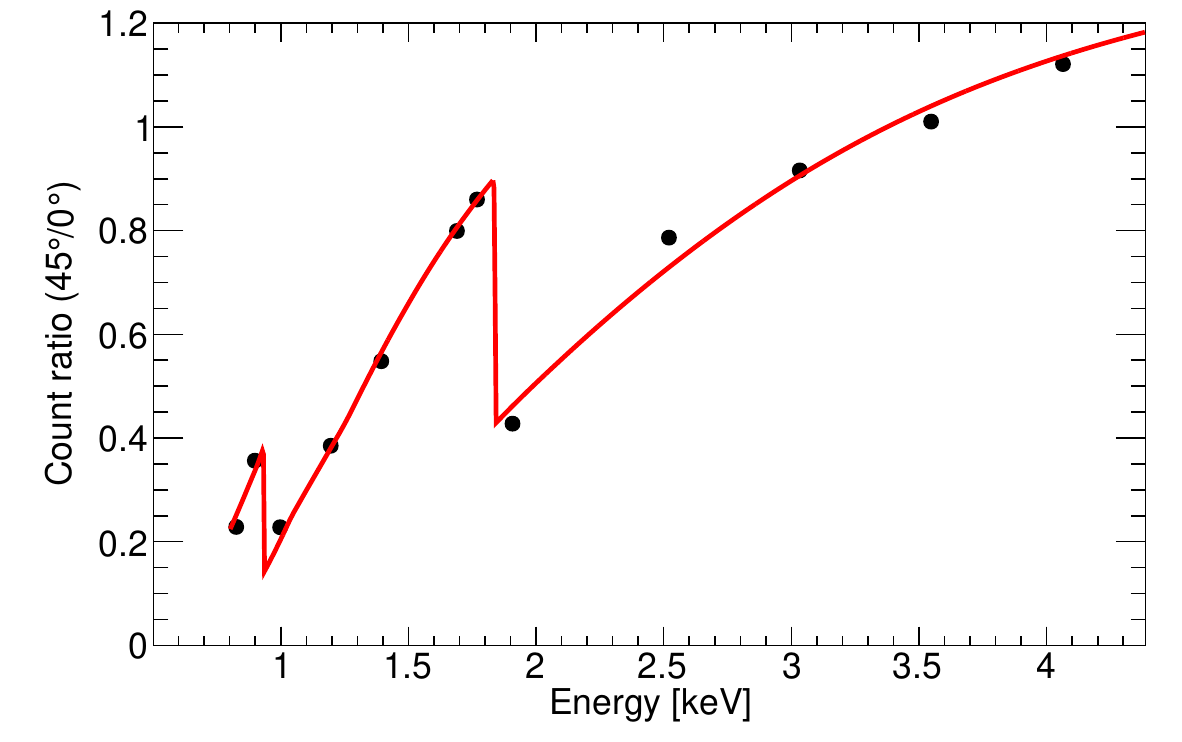}
\caption{({\it Left}) Schematic picture of the slant incidence method.
({\it Right}) Ratio of the detected count rate with an incident angle of 45$^\circ$ against that of 0$^\circ$ fitted with a 4-layer model (red; see texts for details).
}
\label{fig:qe_uvsor}
\end{figure*}

In addition to the measurement using the reference sensors, we also conducted the sensitive and insensitive layer measurements with the slant incidence method~\cite{Hayashida2003}.
{ As illustrated in the left panel of Fig.~\ref{fig:qe_uvsor}, X-rays are incident on the sensor at an angle $\theta$ with respect to the surface normal. At non-zero incident angles, the path lengths of X-rays through both the insensitive and sensitive layers increase by a factor of $1/\cos\theta$ compared with normal incidence.}
Thus, a ratio $R(E)$ of the detected count rate at an incident angle $\theta$ to the count rate at $0^\circ$ is expressed as
\begin{eqnarray}
R(E) &=& \frac{\exp\left(-\sum\mu_{\rm insens}d_{\rm insens}/\cos\theta\right)}
{\exp\left(-\sum\mu_{\rm insens}d_{\rm insens}\right)}\nonumber\\
&&\times
\frac{1-\exp\left(-\mu_{\rm Si}d_{\rm sens}/\cos\theta\right)}
{1-\exp\left(-\mu_{\rm Si}d_{\rm sens}\right)},
\end{eqnarray}
and determined independently from the incident X-ray intensity.
The first factor indicates the change in insensitive layer thickness, and the second factor indicates the change in sensitive layer thickness.
The summation $\sum \mu_{\rm insens}d_{\rm insens}$ in the first factor accounts for the effect of multiple insensitive layers, where $\mu_{\rm insens}$ is the absorption coefficient and $d_{\rm insens}$ is the thickness of each insensitive layer.

We performed this experiment at another synchrotron radiation facility, UVSOR, in Japan.
We used a soft X-ray beamline BL2A in UVSOR, which serves monochromatic X-rays at energies from 0.6~keV to 4.0~keV~\cite{Hiraya1992}.
This soft X-ray band is sensitive to the thickness of the insensitive layer because of its relatively large absorption coefficient.
Since these soft X-rays are strongly affected by the atmospheric attenuation, the GMAX0505 sensor was installed in a vacuum chamber.
The sensor was connected to a goniometer attached to one of the chamber's ports, allowing the sensor to be rotated relative to the incident X-rays.
We irradiated X-rays with two incident angles of $0^\circ$ and $45^\circ$, and evaluated the count rate for each incident angle.

As a result of the experiment, we obtained the count ratio between $45^\circ$ and $0^\circ$ as shown in the right panel of Fig.~\ref{fig:qe_uvsor}.
Clearly, we can see the copper (Cu) L-edge at 0.93~keV and the silicon (Si) K-edge at 1.84~keV, indicating the presence of Cu and Si in the insensitive layer.
Since Cu is often used as a metal layer in recent CMOS circuits, it is reasonable that it is present in the CMOS readout circuits implemented on the irradiated side (front side in GMAX0505).
In addition to Cu and Si, we assumed an additional SiO$_2$ layer as the insensitive layer to reproduce the measured Si K-edge depth while keeping the overall attenuation level.
This is also reasonable because SiO$_2$ is a common insulator material used in CMOS circuits.
By combining these, we adopted a 4-layer model composed of a sensitive Si layer and 3 insensitive layers with Si, SiO$_2$, and Cu.
With this model, the experimental data were successfully reproduced as shown in the right panel of Fig.~\ref{fig:qe_uvsor}.
Considering the systematic uncertainty in the X-ray incident angle of $\pm1^\circ$, we obtained the best-fit thicknesses of $6.2\pm2.0{\rm ~\mu m}$ (sens. Si), $0.8\pm0.4{\rm ~\mu m}$ (insens.~Si), $2.1\pm0.4{\rm ~\mu m}$ (SiO$_2$), and $0.24\pm0.04{\rm ~\mu m}$ (Cu).

\begin{figure}
\centering
\includegraphics[width=\hsize]{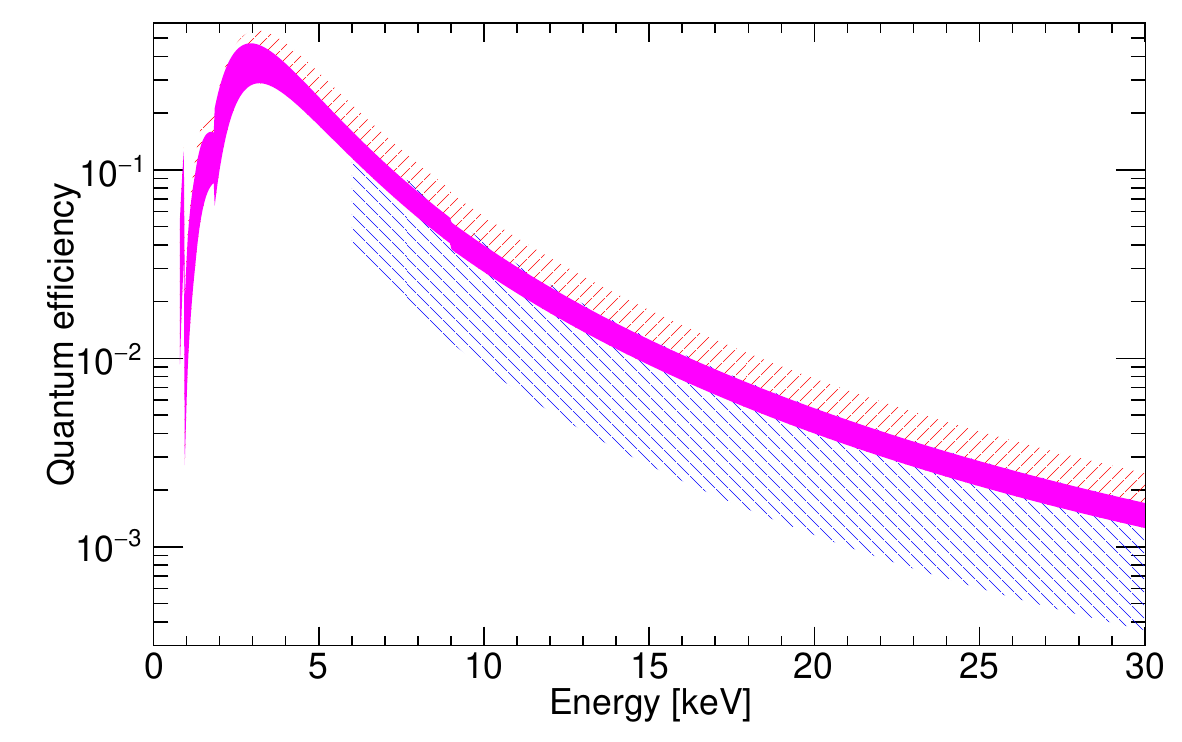}
\caption{Estimated QE based on two experiments at SPring-8 and UVSOR.
The orange and blue shaded regions are QEs based on experiments at SPring-8 and UVSOR, respectively.
The magenta region indicates the best estimation of QE, where two experimental results overlap.
}
\label{fig:qe}
\end{figure}

As shown in Fig.~\ref{fig:qe}, combining the experimental results at SPring-8 and UVSOR yields the best estimate of the QE of GMAX0505.
{ In this figure, the UVSOR measurements were performed only at energies from 0.8 to 4.0 keV, but we estimated quantum efficiencies up to 30 keV based on the estimated thicknesses of the sensitive and insensitive layers.}
The two sets of results overlap within their systematic uncertainties.
The sensitive-layer thickness ranges inferred from the two methods overlap between 4.2 and 5.7~$\mu$m.
This overlap provides a consistent estimate of the sensitive-layer thickness based on the two measurements.
The estimated QE reaches 30--40\% at around 3~keV and decreases to 0.1--0.2\% at 30~keV.
At around 10~keV, the estimated QE is 3--4\%, which is particularly relevant for solar-flare X-ray polarimetry.

\section{Sensitivity to the solar flare X-ray polarization}\label{sec:feasibility}
We finally estimate the polarization sensitivity for the solar flare X-ray, ${\rm MDP}_{99}$, with GMAX0505 by combining the MF and QE of GMAX0505, which were experimentally evaluated at two synchrotron radiation facilities.
In Eq.~\ref{eq:mdp}, the effective area $A_{\rm eff}$, X-ray flux $F_{\rm x}$, and exposure time $T_{\rm exp}$ should be determined, except for the measured MF $M$ and QE $\epsilon$.
For this sensitivity estimate, we assumed a compact X-ray mirror similar to that used in the FOXSI rocket experiment~\cite{Christe2016}.
This mirror has an effective area of $A_{\rm eff}\simeq 20{\rm ~cm^2}$ at 10~keV, decreasing to $A_{\rm eff}\simeq 5{\rm ~cm^2}$ at 15~keV.
Regarding the X-ray flux $F_{\rm x}$, we adopted the spectral shape reported by Jeffrey et al.~\cite{Jeffrey2020} and normalized the spectrum to the flux levels of C1-, M1-, and X1-class flares.
The exposure time $T_{\rm exp}$ was set to 1000~s.

\begin{figure}
\centering
\includegraphics[width=\hsize]{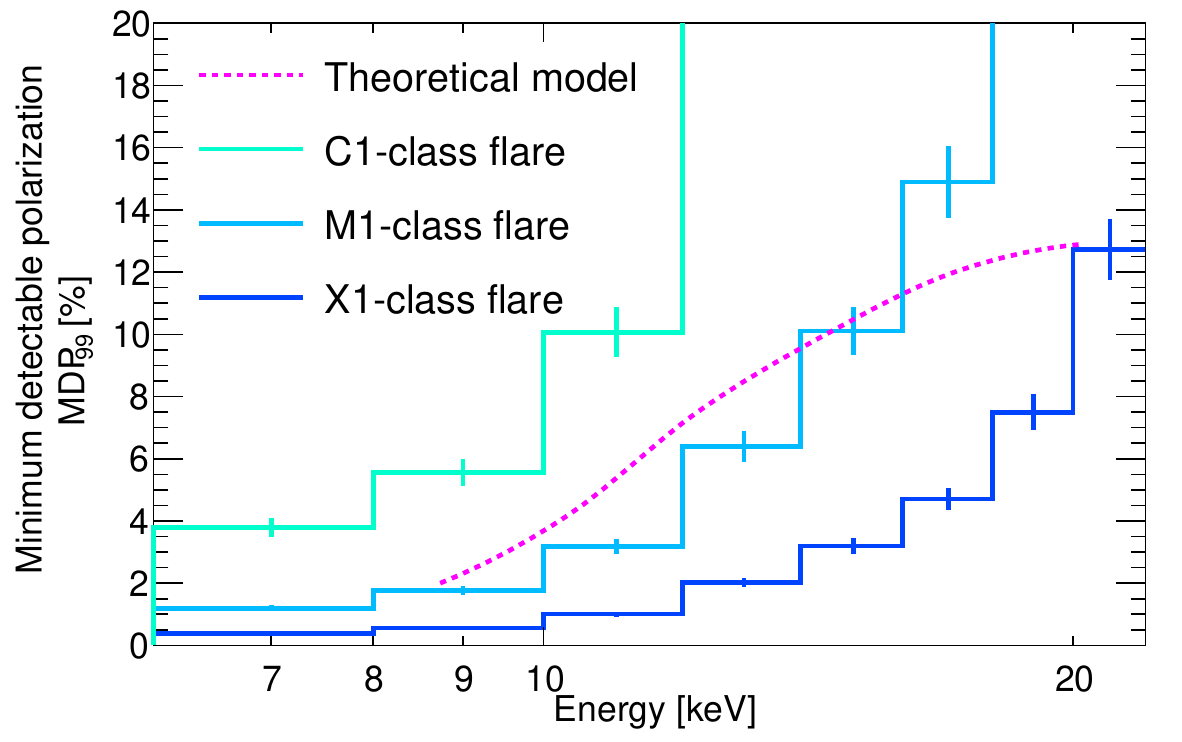}
\caption{Minimum detectable polarization ${\rm MDP}_{99}$ estimated based on our experimental measurements of MF and QE.
The { solid} lines are ${\rm MDP}_{99}$ for C1-, M1-, X1-class flares, and the dashed curve is the theoretically expected polarization degree based on Jeffrey~et~al.~\cite{Jeffrey2020}.
}
\label{fig:mdp}
\end{figure}

The estimated polarization sensitivity ${\rm MDP}_{99}$ is shown in Fig.~\ref{fig:mdp}.
It was calculated with an energy bin width of 2~keV.
At the 10--12~keV bin, ${\rm MDP}_{99}$ is below 1\% for X1-class flares and around 2\% for M1-class flares.
For C1-class flares, the ${\rm MDP}_{99}$ increases to approximately 7\%, primarily because of the lower X-ray flux.
At higher energies, ${\rm MDP}_{99}$ gets worse rapidly, primarily due to the sharp decline in the incident X-ray flux, as well as lesser contributions from decreases in the QE $\epsilon$ and the effective area $A_{\rm eff}$.
For comparison, the theoretically expected polarization level from Jeffrey~et~al.~\cite{Jeffrey2020} is also overplotted in Fig.~\ref{fig:mdp}.
For M1-class flares, the estimated ${\rm MDP}_{99}$ is below the theoretically predicted polarization degree over the 10--15~keV energy range.
These results suggest that the fine-pixel CMOS polarimeter could detect polarization at the few-percent level in M-class solar flares under the assumed observing conditions.

\section{Conclusions}
We developed a solar-flare X-ray polarimeter based on a fine-pixel CMOS sensor. The polarimeter system consists of a front-illuminated CMOS sensor, GMAX0505, with a pixel size of 2.5~$\mu$m and a Zynq-based readout board, SPMU-002. By increasing the LVDS data rate and parallelizing data transfer over 24 channels, we achieved high-speed data transfer to DDR4 memory at 70~fps. We also implemented onboard data reduction in the PL and X-ray event data retrieval in the PS. With this data reduction scheme, the system achieved data acquisition at 70~fps with a frame-loss fraction of less than 1\% for data rates of up to 40,000 pixels per frame, corresponding to more than $10^5$ events per second when a $5\times5$ pixel region is read out for each event. This throughput is sufficient for the expected count rate from X-class solar flares.

We also experimentally evaluated the MF and QE of GMAX0505 at two synchrotron radiation facilities, SPring-8 and UVSOR. The measured MF was 5--15\% over the 6--22~keV energy range. By combining two independent methods to characterize the sensitive and insensitive layers, we estimated a sensitive silicon thickness of approximately 5~$\mu$m and insensitive layers consisting of 0.8~$\mu$m of Si, 2.1~$\mu$m of SiO$_2$, and 0.24~$\mu$m of Cu. These results yield an estimated QE of 3--4\% at 10~keV. Using the measured MF and QE, we estimated the polarization sensitivity assuming a compact mirror similar to that used in the FOXSI rocket. The results indicate that the system could detect X-ray polarization at a few-percent level for M-class solar flares.

\section*{Acknowledgments}       
This work was supported by JSPS KAKENHI Grant Number JP24K00638.
The synchrotron radiation experiments were performed at the BL20B2 of SPring-8 with the approval of the Japan Synchrotron Radiation Research Institute (JASRI) (Proposal No. 2024A1480, and 2023A1476).
A part of this work was conducted at the BL2A of UVSOR Synchrotron Facility, Institute for Molecular Science (IMS program 24IMS6004).





%
%




\printcredits

\bibliographystyle{cas-model2-names}

\bibliography{report} 



\end{document}